\documentclass{article}
\usepackage[preprint, nonatbib]{tackling_climate_workshop_style}
\usepackage{graphicx}
\usepackage{subcaption}
\usepackage[utf8]{inputenc}
\usepackage[T1]{fontenc}
\usepackage{hyperref}
\usepackage{url}
\usepackage{amsmath}
\usepackage{booktabs}
\usepackage{amsfonts}
\usepackage{nicefrac}
\usepackage{microtype}

\title{Towards Global 1\,km, 1\,hr Precipitation Data with Diffusion-Based Data Assimilation}
\author{
    Shivanshi Singh \\
    Ashoka University
    \And
    Anirudh Avireddy \\
    Shiv Nadar University
    \And
    Manmeet Singh \\
    Western Kentucky University
    \And
    Ayush Raj \\
    IISER Pune, Ashoka University
    \And
    Saptarishi Dhanuka \\
    Ashoka University
    \And
    Parthasarathi Mukhopadhyay \\
    Ashoka University
    \And
    Sandeep Juneja \\
    Ashoka University
}
\date{}

\begin{document}

\maketitle
\begin{abstract}
Spatially complete, kilometer-scale hourly precipitation fields are critical for flood risk assessment, yet dense gridded analyses cover only a fraction of the globe. We present a framework that (i)~learns a conditional diffusion prior for ${\sim}800$-m hourly precipitation from coarse MSWEP fields and spatiotemporal covariates over CONUS, and (ii)~steers this prior at inference time with sparse observations via score-based data assimilation (SDA). On 512 held-out cases, SDA reduces RMSE relative to both the learned prior and Shepard interpolation across 16--512 observations per patch. SDA's improvement over the prior grows with observation density, while its advantage over Shepard is largest under sparse coverage. Because the observation operator is applied only at inference, station configurations can change without retraining---supporting future transfer to data-sparse regions.
\end{abstract}

\section{Introduction}

Precipitation varies at spatial and temporal scales unresolved by global reanalysis and satellite products. Flash floods, landslides, and urban inundation are driven by kilometer-scale, sub-daily rainfall structure~\cite{kidd2011global}, yet dense gridded analyses such as the NOAA Analysis of Record for Calibration (AORC)~\cite{aorc2024} exist only over limited domains. In many flood-prone regions---including monsoonal South Asia and tropical river basins---precipitation monitoring relies on sparse gauge networks, and global products such as MSWEP~\cite{beck2019mswep} remain too coarse for localized hydrologic applications.

Machine-learning downscaling can sharpen coarse precipitation fields, but deterministic methods produce smooth outputs that underestimate extremes~\cite{mardani2024residualcorrectivediffusionmodeling}. Generative models learn conditional distributions of fine-scale fields and recover unresolved variability, but a learned downscaler alone cannot incorporate event-specific observations. Score-based data assimilation (SDA) addresses this by combining a learned generative prior with sparse observations at inference time~\cite{rozet2023scorebaseddataassimilation, song2021scorebased}. Manshausen et al.~\cite{manshausen2025generative} demonstrated SDA for sparse weather stations in a kilometer-scale atmospheric model; we extend this approach to precipitation downscaling.

We train a conditional EDM2 diffusion model~\cite{karras2024edm2} on high-resolution AORC precipitation residuals relative to coarse MSWEP, and use the resulting distribution as an assimilable prior for sparse observations. Because the observation operator enters only at inference, the framework accommodates spatially and temporally varying station networks without retraining---a property essential for future transfer to regions where gauge configurations differ from the training domain.

\section{Methodology}
\subsection{Conditional Diffusion Prior}
We formulate precipitation downscaling as conditional generation of high-resolution residual fields. Let $P$ denote hourly AORC precipitation on the ${\sim}800$-m target grid and $P_c$ the corresponding MSWEP~V2 field (3-hourly, 0.1\textdegree) bilinearly interpolated to the AORC grid; each 3-hourly MSWEP value is held constant for its three constituent hours. We define the precipitation residual $R = P - P_c$ and apply a signed log transformation and standardization:
\begin{equation}
z = \operatorname{sign}(R)\log(1+|R|), \qquad x_0 = \frac{z - \mu_z}{s_z},
\end{equation}
where $\mu_z$ and $s_z$ are estimated from 2020--2021 training data. The model is conditioned on $P_c$ and spatiotemporal covariates: topography, sky-view factor, cosine solar zenith angle, geographic coordinates, and sinusoidal time encodings.

We use an EDM2 magnitude-preserving U-Net (69.3M parameters)~\cite{karras2024edm2} with EDM preconditioning~\cite{karras2022edm}. Training minimizes a precipitation-aware weighted MSE:
\begin{equation}
\mathcal{L} = \mathbb{E}\left[\frac{\sum_{u \in \Omega} w_u \frac{\sigma^2+1}{\sigma^2}(D_{\theta,u} - x_{0,u})^2}{\sum_{u \in \Omega} w_u}\right],
\end{equation}
where $\Omega$ denotes valid pixels and $w_u = \operatorname{clip}[1 + 1.5\log(1+P_u) + 1.5\log(1+|P_u - P_{c,u}|),\, 1,\, 15]$ upweights wet and high-residual pixels. Training uses $256\!\times\!256$ patches with wet-aware importance sampling ($\gamma\!=\!1$, $\lambda\!=\!0.5$, $m\!=\!0.7$). We compare EDM2 against linear flow, linear denoiser, and trigonometric denoiser formulations sharing the same architecture, conditioning, and training patches to select the prior.

\subsection{Score-Based Data Assimilation}
We use the conditional EDM2 distribution $p_\theta(P \mid \mathbf{c})$ as a learned prior for assimilating sparse precipitation observations. Given observations $y$ at locations $\mathcal{O}$, the posterior score decomposes as:
\begin{equation}
\nabla_{x_t} \log p(x_t \mid y, \mathbf{c}) = \nabla_{x_t} \log p_\theta(x_t \mid \mathbf{c}) + \nabla_{x_t} \log p(y \mid x_t).
\label{eq:posterior}
\end{equation}

The observation operator $\mathcal{H}$ maps the high-resolution precipitation field to observation space using Gaussian spatial averaging with scale $\sigma_f = 2$ pixels ($\approx$1.6~km), modeling representativeness error between point gauge measurements and ${\sim}800$-m grid cells:
\begin{equation}
\mathcal{H}_{\sigma_f}[P]_i = \frac{\sum_j K_{\sigma_f}(\|i\!-\!j\|)\, V_j\, P_j}{\sum_j K_{\sigma_f}(\|i\!-\!j\|)\, V_j},
\end{equation}
where $K_{\sigma_f}$ is a Gaussian kernel and $V_j$ is a validity mask. Synthetic observations are generated by sampling valid AORC pixels, applying $\mathcal{H}$, and adding Gaussian noise ($\sigma_{\mathrm{obs}} = 0.5~\mathrm{mm\,h^{-1}}$); perturbed values below zero are clipped to zero:
\begin{equation}
y_i = \max\bigl(0,\;\mathcal{H}_{\sigma_f}[P_{\mathrm{AORC}}]_i + \eta_i\bigr), \quad \eta_i \sim \mathcal{N}(0, \sigma_{\mathrm{obs}}^2).
\end{equation}

At each reverse-diffusion step with noise level $\sigma_t$, the Tweedie denoised estimate $\hat{x}_0 = D_\theta(x_t, \sigma_t, \mathbf{c})$ is converted to physical precipitation via the inverse transform: $\hat{z} = s_z\hat{x}_0 + \mu_z$, $\hat{R} = \operatorname{sign}(\hat{z})[\exp(|\hat{z}|)-1]$, $\hat{P} = \max(0,\, P_c + \hat{R})$. The observation likelihood gradient is evaluated in physical precipitation space on $\hat{P}$:
\begin{equation}
\nabla_{\hat{P}} \log p(y \mid \hat{P}) = -\frac{\lambda_{\mathrm{obs}}}{\sigma_{\mathrm{obs}}^2 + \gamma\,\sigma_t^2}\sum_{i \in \mathcal{O}} \bigl(\mathcal{H}_{\sigma_f}[\hat{P}]_i - y_i\bigr)\,\nabla_{\hat{P}} \mathcal{H}_{\sigma_f}[\hat{P}]_i,
\label{eq:obs_score}
\end{equation}
and backpropagated through the inverse transform and denoiser to obtain $\nabla_{x_t} \log p(y \mid x_t)$ via automatic differentiation. The observation gradient is clipped by per-sample global $L_2$ norm to 10\% of the prior score norm at that step to prevent observation dominance at high noise levels.

Assimilation hyperparameters ($\lambda_{\mathrm{obs}} = 3$, $\gamma = 10^{-3}$, 10\% clipping) were selected on validation patches distinct from the 512 evaluation cases. Posterior samples are drawn by 24-step Heun integration of the combined score~(\ref{eq:posterior}) with four ensemble members; observation counts range from 16 to 512 per patch. Full details of observation generation, the observation operator, likelihood formulation, and SDA sampling are provided in Appendix \ref{app:sda}. 

\section{Experimental Setup}
\paragraph{Datasets.} We use hourly AORC precipitation~\cite{aorc2024} over CONUS as the high-resolution target (2020--2021 training, 2022 evaluation), conditioned on coarse MSWEP~V2~\cite{beck2019mswep} precipitation and the covariates described above. Further dataset details are provided in Appendix ~\ref{app:data_model}.

\paragraph{Prior evaluation.} 512 intensity-balanced 2022 patches (128 each from dry, light, moderate, and heavy regimes, defined by patch-maximum AORC precipitation) are evaluated with eight stochastic samples using 16-step Karras--Heun sampling. Deterministic metrics are from the ensemble mean; CRPS uses all members. We report RMSE, MAE, CRPS, Pearson~$r$, and precipitation-occurrence $F_1$ at $0.1~\mathrm{mm\,h^{-1}}$. The 55k-update EMA checkpoint was selected on held-out 2022 validation patches disjoint from the 512 evaluation cases. Further details of the evaluation protocol and checkpoint selection are given in Appendix \ref{app:evaluation}

\paragraph{Assimilation evaluation.} For each of the same 512 patches, 16--512 valid AORC pixels are randomly selected with nested masks and perturbed with $0.5\text{-}\mathrm{mm\,h^{-1}}$ Gaussian noise. The prior baseline in Table~\ref{tab:sda} uses the same sampler configuration as SDA (4~members, 24 Heun steps, identical noise schedule and random seeds) with observation guidance disabled, ensuring that improvement is attributable to assimilation rather than sampler differences. We compare against Shepard inverse-distance interpolation~\cite{shepard1968}. Details of the Shepard baseline and its evaluation procedure are provided in Appendix \ref{app:shepard}

\section{Results}

\paragraph{Prior selection.}
Table~\ref{tab:prior} compares EDM2 with three alternative generative formulations. EDM2 achieves the best RMSE ($0.574~\mathrm{mm\,h^{-1}}$), CRPS (0.229), and $F_1$ (0.613), and is used as the assimilation prior throughout. The aggregate Pearson~$r$ of 0.246 reflects averaging over all regimes including dry cases where correlation is unstable; patches with undefined correlation are excluded. Stratified by regime, EDM2 achieves $r = 0.366$ on heavy cases ($P_{\max} > 5~\mathrm{mm\,h^{-1}}$), compared with $r = 0.180\text{--}0.189$ for the denoiser variants. 

\begin{table}[t]
\centering
\caption{Prior comparison on the balanced 512-case evaluation set. EDM2 is selected as the assimilation prior. Aggregate $r$ includes dry patches; heavy-regime $r$ is reported in the text.}
\label{tab:prior}
\small
\begin{tabular}{lccccc}
\toprule
Method & RMSE $\downarrow$ & MAE $\downarrow$ & CRPS $\downarrow$ & $r$ $\uparrow$ & $F_1$ $\uparrow$ \\
\midrule
EDM2 & \textbf{0.5741} & \textbf{0.2767} & \textbf{0.2294} & \textbf{0.2458} & \textbf{0.6132} \\
Linear Flow & 0.7060 & 0.4304 & 0.2869 & 0.1423 & 0.3823 \\
Linear Denoiser & 0.7751 & 0.4333 & 0.2646 & 0.1800 & 0.4757 \\
Trig.\ Denoiser & 0.7383 & 0.4158 & 0.2588 & 0.1893 & 0.4788 \\
\bottomrule
\end{tabular}
\end{table}

\paragraph{Sparse-observation assimilation.}
Table~\ref{tab:sda} evaluates SDA across observation densities. SDA improves on the EDM2 prior at every density, with the improvement growing from $-0.057~\mathrm{mm\,h^{-1}}$ at 16~observations to $-0.273~\mathrm{mm\,h^{-1}}$ at 512. SDA also outperforms Shepard at all densities; the margin is largest at 16~observations ($-0.084~\mathrm{mm\,h^{-1}}$), where the learned prior provides structural information that interpolation cannot recover. SDA improves over the prior on 72--83\% of patches. The prior RMSE here (0.6128) differs from Table~\ref{tab:prior} (0.5741) because both protocols use fewer ensemble members (4 vs.\ 8); the comparison within Table~\ref{tab:sda} is internally consistent.

\begin{table}[t]
\centering
\caption{SDA performance across observation densities. All values in $\mathrm{mm\,h^{-1}}$. $\Delta$Prior and $\Delta$Shep are SDA RMSE minus the respective baseline.}
\label{tab:sda}
\small
\begin{tabular}{rrrrrr}
\toprule
Obs. & Prior & Shepard & SDA & $\Delta$Prior & $\Delta$Shep \\
\midrule
16  & 0.6128 & 0.6393 & \textbf{0.5555} & $-$0.0573 & $-$0.0838 \\
32  & 0.6128 & 0.5854 & \textbf{0.5377} & $-$0.0751 & $-$0.0477 \\
128 & 0.6128 & 0.4831 & \textbf{0.4617} & $-$0.1511 & $-$0.0214 \\
256 & 0.6128 & 0.4286 & \textbf{0.3976} & $-$0.2152 & $-$0.0310 \\
512 & 0.6128 & 0.3861 & \textbf{0.3403} & $-$0.2725 & $-$0.0458 \\
\bottomrule
\end{tabular}
\end{table}

\begin{figure}[h]
    \centering
    \begin{minipage}[t]{0.48\textwidth}
        \centering
        \includegraphics[width=\textwidth]{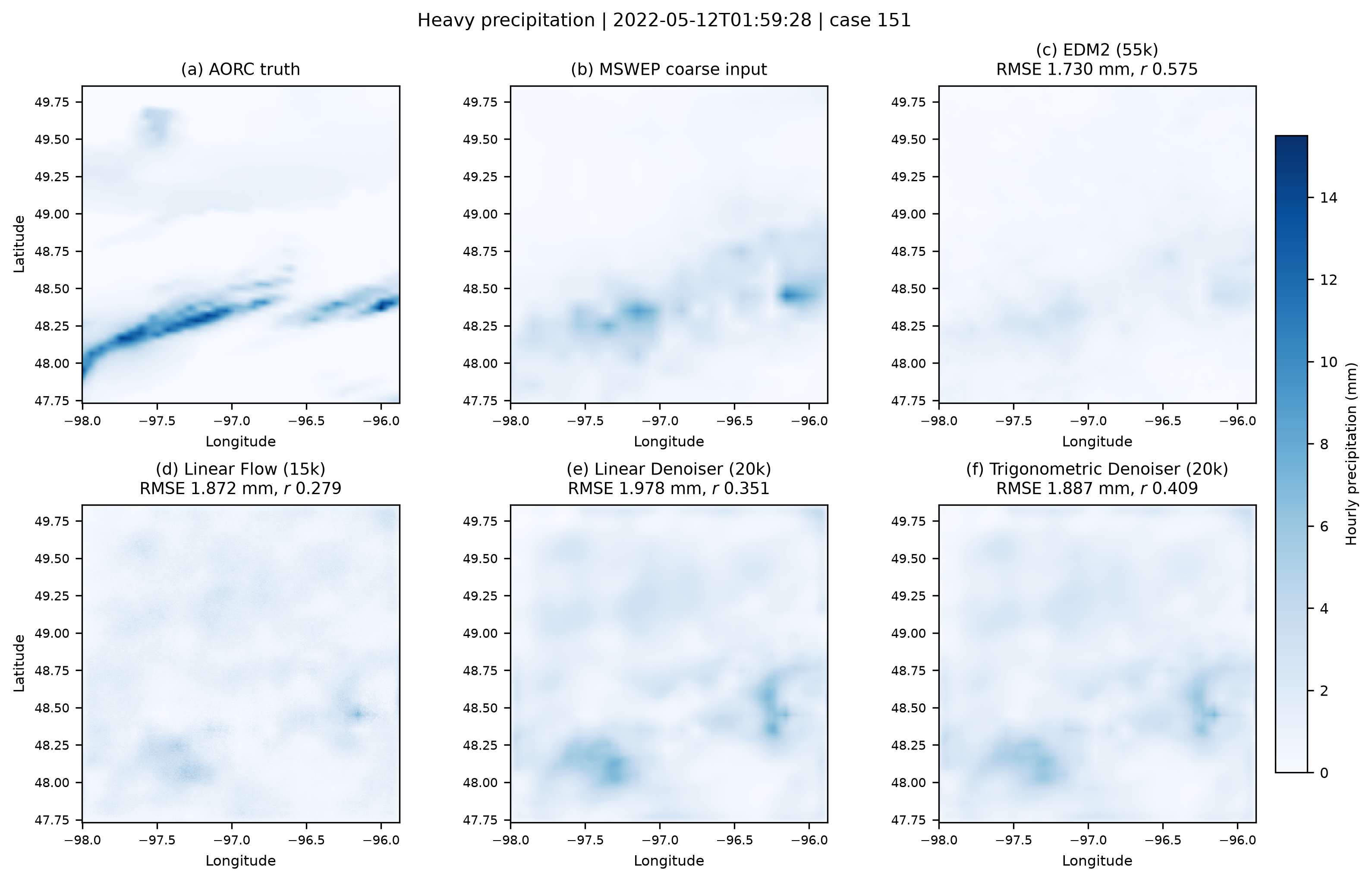}

        \vspace{1mm}
        \textbf{(a)} Ensemble-mean fields for a heavy case. Smoothing reflects spatial uncertainty across realizations.
    \end{minipage}%
    \hfill
    \begin{minipage}[t]{0.48\textwidth}
        \centering
        \includegraphics[width=\textwidth]{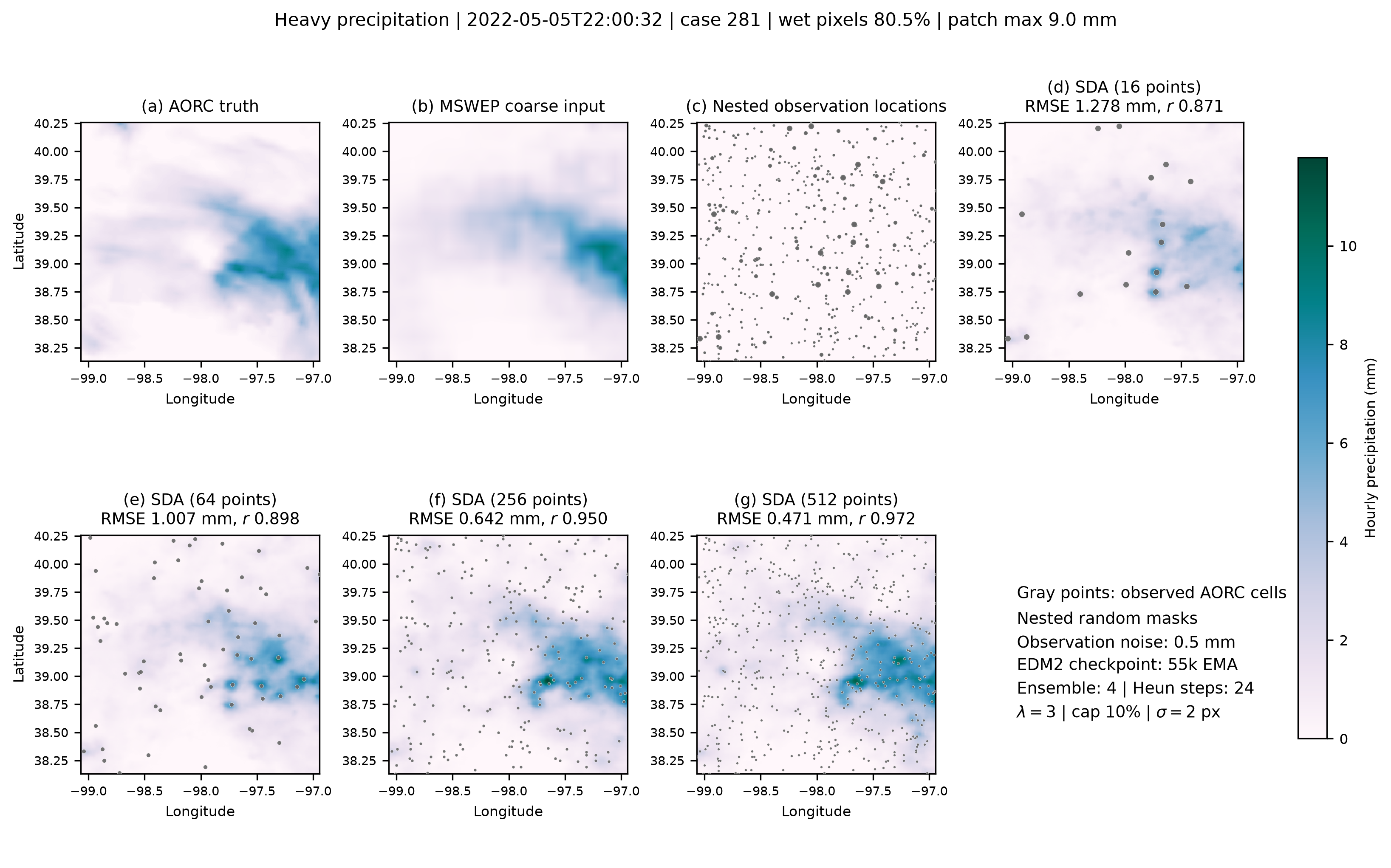}

        \vspace{1mm}
        \textbf{(b)} Illustrative SDA reconstructions with 16--512 observations (gray dots).
    \end{minipage}
    \caption{(a)~Ensemble-mean precipitation is smooth because individual realizations represent spatial uncertainty in feature placement; single samples recover localized structure. (b)~SDA progressively recovers fine-scale precipitation as observation density increases. Quantitative results across all 512 cases are in Table~\ref{tab:sda}.}
    \label{fig:qualitative}
\end{figure}

\paragraph{Qualitative evaluation.}
Figure~\ref{fig:qualitative}(a) compares ensemble-mean fields for a heavy case ($P_{\max} = 15.5~\mathrm{mm\,h^{-1}}$); the mean is smooth because individual realizations place features at offset locations, reflecting spatial uncertainty. Panel~(b) shows an illustrative SDA case; quantitative performance across all 512 patches is in Table~\ref{tab:sda}.

\section{Discussion and Limitations}
We presented a framework combining a conditional diffusion prior for kilometer-scale hourly precipitation with score-based data assimilation of sparse observations. The EDM2 prior encodes high-resolution precipitation structure learned from AORC ($r = 0.366$ on heavy cases); SDA steers this prior with sparse observations at inference time, reducing RMSE relative to both the prior and Shepard interpolation across 16--512 observations per patch without retraining.

Several limitations should guide interpretation. Assimilation uses synthetic AORC-derived observations, not real gauges with their siting biases and network irregularities. Only ensemble-mean RMSE is reported; probabilistic metrics (CRPS, reliability) and flood-relevant scores (CSI, Fractions Skill Score) are needed to characterize the posterior fully. Shepard is a deliberately simple baseline; kriging, optimal interpolation, and a hybrid prior-plus-interpolated-residuals correction should be tested to isolate the diffusion-based contribution. Geographic coordinates in the conditioning vector encode CONUS-specific location information that may inhibit global transfer; zero-shot evaluation on a non-CONUS domain would quantify geographic portability. This study remains a controlled CONUS proof of concept; transfer to data-sparse regions with real gauge assimilation and independently withheld stations is the critical next step.

\bibliographystyle{unsrt}
\bibliography{references}
\section{Appendix}
\appendix

\section{Data, Preprocessing, and Model Configuration}
\label{app:data_model}
\subsection{Data and Spatial Domain}

We use hourly precipitation from the AORC dataset as the high-resolution target and
MSWEP as the coarse-resolution conditioning field. AORC 2020--2021 are used for
training and 2022 is held out for evaluation. The experiments are performed over
CONUS, cropped to
\[
24^\circ \leq \phi \leq 50^\circ,\qquad
235^\circ \leq \lambda_{0-360} \leq 293.5^\circ.
\]
Training examples are $256\times256$ patches extracted with a stride of 128 pixels.
A spatial patch center is retained when fewer than 5\% of pixels in a reference
patch are invalid or negative. Per-sample validity masks are recomputed at the
actual timestamp.

MSWEP is linearly interpolated to each AORC patch and used as the coarse-resolution
precipitation field. AORC and MSWEP timestamps are matched after rounding to the
nearest hour. No ERA5 variables are used.

\subsection{Residual Representation}

Let $P$ denote AORC precipitation and $C$ the interpolated MSWEP precipitation,
both in mm. The model predicts the AORC--MSWEP residual,
\[
R=P-C.
\]
We apply a signed logarithmic transformation followed by standardization:
\[
z=\operatorname{sign}(R)\log(1+|R|),\qquad
x_0=\frac{z-\mu_z}{s_z},
\]
where the training-set statistics are
\[
\mu_z=-0.0067324,\qquad s_z=0.2166620.
\]
There is no separate log-normalization of AORC precipitation.

For a predicted normalized residual $\hat{x}_0$,
\[
\hat{z}=s_R\hat{x}_0+\mu_R,
\]
\[
\hat{R}=\operatorname{sign}(\hat{z})
       [\exp(|\hat{z}|)-1],
\]
and the physical precipitation field is reconstructed as
\[
\hat{P}=\max(0,C+\hat{R}).
\]

\subsection{Conditioning Variables}

The model receives ten conditioning channels: standardized topography, standardized
sky-view factor, standardized $\log(1+C)$, cosine solar zenith angle, normalized
latitude and longitude, and sinusoidal encodings of day-of-year and UTC hour.
Latitude and longitude are clipped after normalization. The solar-zenith feature
is computed from latitude, longitude, day-of-year, and UTC time.

The training statistics for the coarse precipitation and static fields are computed
from the 2020--2021 training data. The resulting network therefore has one noisy
target channel and ten conditioning channels.

\subsection{EDM2 Architecture and Training}

We use the raw NVIDIA EDM2 magnitude-preserving U-Net with Karras EDM
preconditioning. The network operates at $256\times256$ resolution with base
width 64, channel multipliers $(1,2,4,8)$, two residual blocks per resolution,
and self-attention at $32\times32$. The model contains 69,321,693 parameters.

Training samples noise according to
\[
\log\sigma\sim\mathcal{N}(-1.2,1.2^2),\qquad \sigma_{\mathrm{data}}=1.
\]
The model is trained with the EDM-weighted masked MSE and precipitation-aware
pixel weighting,
\[
w(P,C)=
\operatorname{clip}\left[
1+1.5\log(1+P)+1.5\log(1+|P-C|),1,15
\right],
\]
using
\[
\mathcal{L}
=
\frac{1}{B}\sum_b
\frac{
\sum_x M_b(x)w_b(x)w_{\rm EDM}(\sigma_b)
[D_{\theta,b}(x)-x_{0,b}(x)]^2
}{
\max\left(1,\sum_xM_b(x)w_b(x)\right)
},
\]
where
\[
w_{\rm EDM}(\sigma)
=
\frac{\sigma^2+\sigma_{\rm data}^2}
{(\sigma\sigma_{\rm data})^2}.
\]

Patches are sampled using a mixture of wetness, residual intensity, and uniform
sampling to reduce the dominance of dry patches. The completed EDM2 run used
80,000 updates, global batch size 16, AdamW with learning rate
$1.5\times10^{-4}$, zero weight decay, gradient clipping at 1, bfloat16
mixed precision, and EMA decay 0.999. The 55k EMA checkpoint is used for the
prior comparison.

\subsection{Prior Sampling}

EDM sampling uses the Karras schedule
\[
\sigma_i=
\left[
\sigma_{\max}^{1/\rho}
+\frac{i}{N-1}
(\sigma_{\min}^{1/\rho}-\sigma_{\max}^{1/\rho})
\right]^\rho,
\]
with $\rho=7$, $\sigma_{\max}=80$, and $\sigma_{\min}=0.02$, and second-order
Heun integration. The final prior comparison uses 16 sampling steps and eight
ensemble members. These settings are distinct from the SDA sampling protocol
described below.
\section{Alternative Generative Formulations}
\label{app:alternatives}

To test whether the choice of generative formulation affects the learned precipitation
prior, we compare EDM2 with Linear Flow and two stochastic-interpolant denoisers.
All alternatives use the same conditional U-Net architecture, conditioning variables,
training patches, precipitation-aware pixel weighting, and training data.

Let $x_1$ denote the normalized signed-log precipitation residual and
$\epsilon\sim\mathcal{N}(0,I)$.

\paragraph{Linear Denoiser.}
The linear path is
\[
x_t=(1-t)\epsilon+t x_1,
\]
and the network predicts the clean endpoint,
\[
D_\theta(x_t,t,c)\approx x_1.
\]

\paragraph{Trigonometric Denoiser.}
The trigonometric path is
\[
x_t=
\cos\left(\frac{\pi t}{2}\right)\epsilon+
\sin\left(\frac{\pi t}{2}\right)x_1,
\]
with the same clean-endpoint prediction target.

\paragraph{Linear Flow.}
Linear Flow uses the linear path but predicts its velocity directly:
\[
v_\theta(x_t,t,c)\approx
\frac{d x_t}{dt}=x_1-\epsilon.
\]

For the denoisers, the predicted endpoint is converted to the corresponding
stochastic-interpolant score before constructing the probability-flow velocity.
Training noise is sampled log-uniformly over
$\sigma\in[0.02,80]$. Denoiser sampling uses the Karras effective-noise schedule,
while Linear Flow is integrated at uniformly spaced path times.

The final 512-case comparison uses checkpoints at 55k (EDM2), 15k (Linear Flow),
20k (Linear Denoiser), and 20k (Trigonometric Denoiser). The balanced evaluation
set is not used for checkpoint selection.
\section{Evaluation Protocol}
\label{app:evaluation}

The prior comparison uses a balanced set of 512 unique 2022 AORC patches:
128 dry, 128 light, 128 moderate, and 128 heavy cases. Categories are defined
from patch-maximum precipitation:
\[
\text{dry}:P_{\max}=0,\qquad
\text{light}:0<P_{\max}\leq2.5,
\]
\[
\text{moderate}:2.5<P_{\max}\leq7.5,\qquad
\text{heavy}:P_{\max}>7.5\ {\rm mm}.
\]
All prior models are evaluated using eight stochastic samples; deterministic metrics
are computed from the ensemble mean, while CRPS uses the full ensemble.

For patch $k$ with valid pixel set $\Omega_k$, RMSE and MAE are
\[
\mathrm{RMSE}_k=
\sqrt{
\frac{1}{|\Omega_k|}
\sum_{x\in\Omega_k}
(\bar P_k(x)-P_k(x))^2
},
\]
\[
\mathrm{MAE}_k=
\frac{1}{|\Omega_k|}
\sum_{x\in\Omega_k}
|\bar P_k(x)-P_k(x)|.
\]
Headline metrics are averages of the per-patch quantities rather than pooled
pixel-level statistics. Bias is the corresponding mean signed error, and Pearson
correlation is computed per patch and averaged over finite values.

The empirical ensemble CRPS is
\[
\mathrm{CRPS}
=
\frac{1}{|\Omega|}
\sum_x
\left[
\frac{1}{M}\sum_m|P_m(x)-P(x)|
-
\frac{1}{2M^2}\sum_{m,n}|P_m(x)-P_n(x)|
\right].
\]
Precipitation occurrence is evaluated using
\[
F_1=\frac{2TP}{2TP+FP+FN}
\]
at a threshold of $0.1$ mm.

\subsection{Rainfall-Regime Evaluation}

Regime-wise results are also computed at the pixel level, using the same four
precipitation ranges. These results should be distinguished from the patch-category
analysis above: patch categories are assigned from the maximum precipitation in
each patch, whereas pixel regimes classify individual pixels by their precipitation
value.

\subsection{Checkpoint Selection}

The reported EDM2 checkpoint is 55k. It was selected from checkpoints between
35k and 80k using a separate 2022 screening set rather than from the final balanced
512-case evaluation set. The SI/flow checkpoints reported in the main comparison
are 15k for Linear Flow and 20k for both denoisers.

The final 512-case evaluation was performed only after checkpoint selection.

\section{Sparse-Observation Data Assimilation}
\label{app:sda}

\subsection{Observation Generation}

For each evaluation patch, valid pixels are randomly permuted and the first
\[
n\in\{16,32,128,256,512\}
\]
locations are selected as observation sites. The same permutation is used across
observation counts, so the masks are nested. Observations are generated in physical
units as
\[
y_i=\max(0,P(x_i)+\epsilon_i),
\qquad
\epsilon_i\sim\mathcal{N}(0,0.5^2\ {\rm mm}^2).
\]
Thus the observations contain the same additive noise across shared locations when
comparing different observation counts. For a fully valid $256\times256$ patch,
512 observations correspond to 0.78125\% pixel coverage.

\subsection{Observation Operator}

The predicted normalized residual is first inverse-transformed to physical
precipitation $\hat P$. To model the spatial footprint of an observation, only the
predicted field is passed through a Gaussian footprint; the observed value $y_i$
remains a noisy point observation. The footprint is
\[
K_{\sigma_f}(r)
=
\exp\left(-\frac{\|r\|^2}{2\sigma_f^2}\right),
\qquad \sigma_f=2\ {\rm pixels},
\]
truncated at $4\sigma_f$ and renormalized using the valid-pixel mask:
\[
H_{\sigma_f}[\hat P]_i
=
\frac{
\sum_j K_{\sigma_f}(i-j)V_j\hat P_j
}{
\sum_j K_{\sigma_f}(i-j)V_j
}.
\]

\subsection{Likelihood and Posterior Score}

The observation likelihood is evaluated in physical precipitation units:
\[
\mathcal{L}_{\mathrm{obs}}
=
\frac{1}{2}
\sum_i M_i
\frac{
\left(H_{\sigma_f}[\hat P]_i-y_i\right)^2
}{
\sigma_{\mathrm{obs}}^2+\gamma(J_i\sigma)^2
},
\]
where $\sigma_{\mathrm{obs}}=0.5$ mm, $\gamma=10^{-3}$, and $J_i$ is the
detached derivative of the inverse residual transformation.

The observation score is
\[
g_{\mathrm{obs}}
=
-\nabla_{x_\sigma}\mathcal{L}_{\mathrm{obs}}.
\]
It is scaled by $\lambda=3$ and constrained to at most 10\% of the prior-score
norm:
\[
g_{\mathrm{cap}}
=
\lambda g_{\mathrm{obs}}
\min\left(
1,
\frac{0.1\|s_{\mathrm{prior}}\|_2}
{\|\lambda g_{\mathrm{obs}}\|_2}
\right).
\]
The posterior score is then
\[
s_{\mathrm{post}}
=
s_{\mathrm{prior}}+g_{\mathrm{cap}}.
\]

\subsection{SDA Sampling}

SDA uses four ensemble members of the 55k EDM2 prior, 24 Heun intervals, and the
Karras schedule with
\[
\rho=7,\qquad
\sigma_{\max}=80,\qquad
\sigma_{\min}=0.02.
\]
Each interval uses a predictor and corrector evaluation, giving 48 model evaluations
per ensemble member. SDA terminates at $\sigma=0.02$ and does not perform the
additional $\sigma=0$ step used in the general EDM sampling protocol.

The final SDA prediction is the ensemble mean in physical precipitation units.

\section{Shepard Baseline}
\label{app:shepard}

Shepard interpolation receives exactly the same sparse observation locations,
noisy precipitation values, observation mask, valid-data mask, and patch boundary
as SDA. The AORC truth is used only for evaluation.

For each valid query pixel $x$, Shepard uses the eight nearest observations with
inverse-square distance weighting:
\[
\hat P_{\mathrm{Sh}}(x)
=
\frac{
\sum_{i\in\mathcal{N}_8(x)}
d(x,x_i)^{-2}y_i
}{
\sum_{i\in\mathcal{N}_8(x)}
d(x,x_i)^{-2}
}.
\]
At observed locations, the corresponding observation is reproduced exactly.

Unlike SDA, Shepard has no access to MSWEP, topography, temporal variables, or a
learned precipitation prior. The comparison therefore tests whether the learned
conditional prior provides useful information beyond direct spatial interpolation
of the same sparse observations.

All SDA and Shepard metrics are evaluated on hidden valid pixels,
\[
\Omega_{\mathrm{hidden}}=V\cap\neg M.
\]

For each patch,
\[
\Delta\mathrm{RMSE}_k
=
\mathrm{RMSE}_{\mathrm{SDA},k}
-
\mathrm{RMSE}_{\mathrm{Shepard},k},
\]
so negative values favor SDA. We report the mean per-patch $\Delta$RMSE and the
percentage of patches for which SDA has lower RMSE:
\[
\mathrm{SDA\ Win\%}
=
100
\frac{
\#\{k:\mathrm{RMSE}_{\mathrm{SDA},k}
<
\mathrm{RMSE}_{\mathrm{Shepard},k}\}
}{K}.
\]

\begin{table}[t]
\centering
\caption{Sparse-observation reconstruction using the final EMA EDM2 prior.
RMSE is the mean per-patch RMSE on hidden valid pixels.}
\label{tab:app_sda}
\begin{tabular}{rccccc}
\toprule
Obs. & Prior & Shepard & SDA & $\Delta$RMSE & Win (\%)\\
\midrule
16  & 0.6128 & 0.6393 & 0.5555 & -0.0838 & 79.10\\
32  & 0.6128 & 0.5854 & 0.5377 & -0.0477 & 75.00\\
128 & 0.6128 & 0.4831 & 0.4617 & -0.0213 & 72.07\\
256 & 0.6128 & 0.4286 & 0.3976 & -0.0310 & 75.78\\
512 & 0.6128 & 0.3861 & 0.3403 & -0.0457 & 82.81\\
\bottomrule
\end{tabular}
\end{table}
\section{SDA Robustness and Limitations}
\label{app:robustness}

\subsection{Likelihood Strength}

On a development set of 128 heavy-rainfall patches, varying the likelihood multiplier
from $\lambda=2$ to $5$ produced hidden RMSEs of 1.0641, 1.0633, 1.0641, and
1.0645 mm, respectively. The corresponding observed-site RMSEs were 0.3639,
0.3583, 0.3561, and 0.3553 mm. The differences in hidden RMSE are small, and
$\lambda=3$ was retained for the final configuration.

\subsection{Observation Footprint}

We evaluated point observations and Gaussian footprints with
$\sigma_f\in\{1,2,4\}$ pixels on the same 128 heavy-rainfall development cases.
Hidden RMSE decreased from 1.0633 mm for point observations to 1.0065, 0.9643,
and 0.9368 mm for $\sigma_f=1,2,4$, respectively. However, the largest footprint
substantially increased observed-site error. We therefore use $\sigma_f=2$ as the
final configuration rather than selecting the footprint solely by hidden RMSE.

\subsection{Failure Cases}

The SDA advantage is not uniform across individual cases. In particular, a small
set of recurrent heavy-rainfall cases remains difficult across observation densities.
Additional tests with alternative fixed or adaptive footprint widths and modified
observation-error formulations did not consistently resolve these failures.
Observation-map conditioning could not be tested without retraining because the
trained EDM2 model has fixed 11-channel inputs.

These cases indicate a remaining limitation in reconstructing localized extreme
precipitation structures from very sparse observations, particularly at larger
distances from observation sites.

\end{document}